\documentclass[aps,prb,twocolumn,10pt,superscriptaddress,showpacs]{revtex4-2}
\usepackage[paperwidth=210mm,paperheight=297mm,centering,hmargin=2cm,vmargin=2.3cm]{geometry}
\usepackage{hyperref}
\usepackage{epsfig}
\usepackage{graphicx}
\usepackage{subfigure}
\usepackage{latexsym}
\usepackage{color}
\usepackage{fullpage}
\usepackage{dcolumn}
\usepackage{bm}
\usepackage[normalem]{ulem}
\usepackage{units}
\usepackage{amsmath}
\usepackage{amssymb}
\usepackage{booktabs}
\usepackage{multirow}

\begin{document}
\title{Stacking disorder and photoluminescence quenching in the two-dimensional hybrid perovskite (PEA)$_2$PbI$_4$ under pressure}

\author{V. Bal\'edent}
\email{victor.baledent@universite-paris-saclay.fr}
\affiliation{Universit\'e Paris-Saclay, CNRS, Laboratoire de Physique des Solides, UMR-8502, 91405, Orsay, France}
\affiliation{Institut universitaire de France (IUF), Paris, France}

\author{N. S. Dhami}
\affiliation{Universit\'e Paris-Saclay, CNRS, Laboratoire de Physique des Solides, UMR-8502, 91405, Orsay, France}
\affiliation{Synchrotron SOLEIL, L'Orme des Merisiers, Saint Aubin BP 48, 91192 Gif-sur-Yvette, France}

\author{M. Verseils}
\affiliation{Synchrotron SOLEIL, L'Orme des Merisiers, Saint Aubin BP 48, 91192 Gif-sur-Yvette, France}

\author{J.-B. Brubach}
\affiliation{Synchrotron SOLEIL, L'Orme des Merisiers, Saint Aubin BP 48, 91192 Gif-sur-Yvette, France}

\author{A. Celeste}
\affiliation{Universit\'e Paris-Saclay, ENS Paris-Saclay, CentraleSup\'elec, CNRS, LuMIn, Gif-sur-Yvette, 91190, France}

\author{G. Trippé-Allard}
\affiliation{Universit\'e Paris-Saclay, ENS Paris-Saclay, CentraleSup\'elec, CNRS, LuMIn, Gif-sur-Yvette, 91190, France}

\author{E. Deleporte}
\affiliation{Universit\'e Paris-Saclay, ENS Paris-Saclay, CentraleSup\'elec, CNRS, LuMIn, Gif-sur-Yvette, 91190, France}
\affiliation{Institut universitaire de France (IUF)}

\author{P. Perrin}
\affiliation{Universit\'e Paris-Saclay, CNRS, Laboratoire de Physique des Solides, UMR-8502, 91405, Orsay, France}

\author{O. Plantevin}
\affiliation{Universit\'e Paris-Saclay, CNRS, Laboratoire de Physique des Solides, UMR-8502, 91405, Orsay, France}

\date{\today}

\begin{abstract}
We report single-crystal x-ray diffraction (XRD), photoluminescence (PL) and far-infrared (FIR) reflectivity measurements on the two-dimensional hybrid perovskite (PEA)$_2$PbI$_4$ under pressure up to 10~GPa. The free-exciton emission red-shifts linearly ($-63$~meV/GPa) while the self-trapped-exciton emission is nearly pressure-independent, and the out-of-plane axis $c$ is much softer than $a$ and $b$. Between 6 and 7~GPa, an abrupt contraction of $a$ and $b$, a strong broadening of the reflections along $c^*$, a strong quenching of the free-exciton PL and an irreversible change of the emission upon decompression appear together. The FIR reflectivity shows no free-carrier response ($\sigma_1\lesssim10~\Omega^{-1}$cm$^{-1}$), which rules out metallization, while an in-plane polar mode hardens from 87 to 119~cm$^{-1}$ between 1 and 4~GPa. We attribute the 6--7~GPa anomalies to a collapse of the stacking order along $c$, which is the most likely origin of the free-exciton PL quenching.
\end{abstract}

\maketitle

\section{Introduction}

Two-dimensional (2D) organic-inorganic halide perovskites of the Ruddlesden-Popper family, $A'_2A_{n-1}B_nX_{3n+1}$, combine the tunable optoelectronic response of their three-dimensional (3D) parent compounds with a markedly improved environmental stability, at the cost of a generally lower charge-transport performance~\cite{Blancon2020}. This trade-off has motivated intense interest in 2D/3D heterostructures for photovoltaics, whose record efficiencies now approach those of crystalline silicon~\cite{Green2022}, as well as in the $n=1$ members of the family as model systems for the physics of quantum- and dielectrically-confined excitons in a lamellar semiconductor.

In (PEA)$_2$PbI$_4$ (PEPI, PEA = phenylethylammonium), the $n=1$ compound studied here, a single layer of corner-sharing PbI$_6$ octahedra is sandwiched between insulating organic bilayers. The resulting confinement raises the free-exciton (FE) binding energy to $E_b\simeq0.26$~eV~\cite{Hong1992,Gauthron2010,Steger2022}, much larger than the thermal energy at room temperature (25~meV), so that the free exciton survives as a well-defined optical transition at 2.4~eV at room temperature. Quantum confinement alone would give a binding energy of about 80--100~meV; the dielectric confinement, which results from the contrast between the dielectric constants of the inorganic layer and of the organic barriers, accounts for the rest of the observed value~\cite{Tanaka2002,Lanty2014,Blancon2018}. A second, broader emission band at lower energy is commonly assigned to a self-trapped exciton (STE), in which the electron-hole pair couples to a local lattice distortion that it induces~\cite{Li2019STE,Yangui2015}. The relative weight of the FE and STE channels, and their respective sensitivity to temperature, strain, and structural disorder, remain debated and are of direct relevance to applications in which broadband ``white-light'' STE emission is either desirable (phosphors) or detrimental (narrow-band LEDs and detectors).

Hydrostatic pressure is a clean thermodynamic handle to tune the interlayer spacing without introducing chemical disorder, and has been used to demonstrate a large, reversible tunability of the PEPI band gap. Liu \textit{et al.}~\cite{Liu2019} combined synchrotron XRD and PL on PEPI up to 20~GPa (with reliable lattice-parameter refinement up to $\sim$6.2~GPa) and reported (i) a strongly anisotropic, quasi-uniaxial compression with the $c$ axis $\sim$24\% softer than $a$ and $b$ on average below 6~GPa, (ii) a continuous 320~meV red-shift of the free-exciton emission fully reversible up to 3.5~GPa, and (iii) an irreversible quenching of the luminescence above 3.5~GPa, with no evidence for a structural phase transition (the triclinic $P\bar{1}$ cell was reported to persist, with the compression merely saturating around 6.2~GPa). Their study did not address the self-trapped exciton.

Here we revisit PEPI under pressure using a laboratory x-ray source and a systematic reversibility protocol, extending the accessible pressure range to $\sim$10~GPa and including the self-trapped-exciton emission in the analysis. We complement these measurements with far-infrared reflectivity under pressure, which probes the low-energy electrodynamics directly: the response of free carriers, if any, and the polar lattice modes of the inorganic framework. We find that the free and self-trapped excitons respond very differently to pressure, and we identify a pressure window, 6--7~GPa, in which several independent observables -- lattice parameters, PL intensity, PL reversibility -- change behavior almost simultaneously. Far-infrared reflectivity, which shows no free-carrier response up to 9~GPa, excludes a bulk metallization in this window: the anomalies are structural, and we argue that the disordering of the stacking along $c$ is the most likely cause of the quenching of the PL above 6~GPa and of the loss of reversibility of the PL.

\section{Experimental Methods}

Single crystals of PEPI were synthesized at the LuMIn laboratory by slow cooling of an aqueous solution containing PEA and PbI$_2$ in a 2:1 ratio in hydroiodic acid. The crystals grow as orange platelets up to a few millimeters wide and below one millimeter thick, with the inorganic layers parallel to the plane of the platelet. Prior to all measurements, crystals were exfoliated with adhesive tape to remove the air-degraded surface layer.

High-pressure measurements were performed in a membrane-driven diamond anvil cell (DAC) with 1~mm culet diamonds, pressure applied to the membrane via compressed helium and hydrostatically transmitted to the sample chamber through a silicone-oil pressure medium, in a CuBe gasket indented to a thickness of 80~$\mu$m with a 500~$\mu$m diameter sample hole.

For PL measurements, pressure was determined from the ruby fluorescence line shift using the IPPS-Ruby2020 scale~\cite{Shen2020},
%\begin{equation}
%P\,[\mathrm{GPa}] = 1.87\times10^{3}\,\frac{\Delta\lambda}{\lambda_0}\left[1+5.63\,\frac{\Delta\lambda}{\lambda_0}\right],
%\end{equation}
with a $\sim$50~$\mu$m ruby sphere loaded next to the sample. PL was excited at 472~nm and collected through a confocal microscope; in order to preserve the weak signal, no long-pass filter was used to reject the excitation in the high-pressure setup, so that the tail of the excitation line appears at the short-wavelength edge of the spectra. In this configuration the sample could not be imaged under illumination, and the DAC was repositioned using a manual translation between the ruby and sample positions at each pressure. Spectra were fit to a sum of two Gaussian lineshapes (FE and STE); the two-Gaussian decomposition is well constrained at low pressure but becomes increasingly ambiguous above $\sim$6~GPa as the two peaks broaden and overlap (see below). Reversibility was assessed with a dedicated protocol alternating measurements at ambient pressure and at a maximum pressure $n$, with $n$ incremented between successive loadings from 1 to 7~GPa on a fresh sample and gasket for each series.

For XRD, pressure was instead determined from the equation of state of a gold powder standard~\cite{Anderson1989} loaded alongside the sample, from short (2~min) exposures analyzed with Dioptas. The sample itself was probed with a Mo microfocus source ($\lambda_{K\alpha}=0.71$~\AA), $100\times100$~$\mu$m$^2$ spot size, 0.5~mrad divergence, with longer exposures (1--10~min) recorded over a series of images while rotating the DAC by 1$^\circ$ increments. Peak search, indexing, and unit-cell refinement were performed with CrysAlis\textsuperscript{Pro}. Above $\sim$5--6~GPa the diffracted intensity decreases markedly and peak positions had to be picked manually, which degrades the precision of the refined cell, particularly along $c^*$: the reflections along this direction become very broad, corresponding to a strongly reduced correlation length along the stacking direction. Above 6.1~GPa, $c$ is therefore obtained from the position of the intensity maximum of these broad reflections: the error bars on $c$ give the uncertainty on this position, whereas the width of the reflections, which measures the loss of stacking order, does not enter them. $a$ and $b$, by contrast, remain well defined over the full measured range, their reflections staying comparatively sharp and indicating a persistent in-plane correlation length.

Far-infrared (FIR) reflectivity under pressure was measured at 300~K at the AILES beamline of the SOLEIL synchrotron facility~\cite{Roy2006,Voute2016}, using a Bruker IFS125 Michelson interferometer equipped with a 4.2~K bolometer detector and a 6~$\mu$m beam splitter; the spectral resolution was set to 2~cm$^{-1}$. The measurements were made on a separate loading of a DAC with 600~$\mu$m culets. Polyethylene, which is transparent in the FIR, was used as pressure-transmitting medium, and the pressure was determined from the ruby fluorescence~\cite{Shen2020}. The two pressure media differ in hydrostaticity, but for the media used in infrared spectroscopy the standard deviation of the pressure in the sample chamber remains below 0.3~GPa at pressures below 10~GPa~\cite{Celeste2019}, so that the pressures of the infrared measurements can be compared with those of the PL and XRD ones to within a few tenths of a GPa. The light impinged at near-normal incidence on the flat face of the platelet, so that the electric field lies in the $ab$ (layer) plane. Reflectivity spectra $R(\omega)$ were obtained by normalizing the intensity reflected by the sample to that reflected by a gold reference. The single-beam intensity $I_0$ reflected by the gold reference peaks near 130~cm$^{-1}$ and falls to $\simeq$12\% of its maximum at 60~cm$^{-1}$, 4\% at 50~cm$^{-1}$, and 2\% at 45~cm$^{-1}$; the spectra, recorded up to 600~cm$^{-1}$, were fitted between 45 and 300~cm$^{-1}$. Before fitting, fast interference fringes of period $\simeq7.5$~cm$^{-1}$ were removed with the fringe-suppression algorithm of Faggin and Hines~\cite{Faggin2004}, which isolates the fringe by digital filtering in the frequency domain and Fourier analysis, and subtracts it from the spectrum without distorting the spectral features. This treatment changes the fitted phonon parameters by less than 0.3~cm$^{-1}$ on $\omega_0$ and 2\% on $\Delta\varepsilon$.

The spectra were fitted with
\begin{equation}
R(\omega)=R_{\mathrm{s}}(\omega)\,F(\omega)+B(\omega),
\label{eq:ir_model}
\end{equation}
where $R_{\mathrm{s}}=|(1-\sqrt{\varepsilon})/(1+\sqrt{\varepsilon})|^2$ is the reflectivity of a semi-infinite sample with dielectric function
\begin{equation}
\varepsilon(\omega)=\varepsilon_\infty+\frac{\Delta\varepsilon\,\omega_0^2}{\omega_0^2-\omega^2-i\gamma\omega},
\label{eq:lorentz}
\end{equation}
i.e. a single Lorentz oscillator of frequency $\omega_0$ (expressed, like the photon energy, in wavenumbers), damping $\gamma$ and oscillator strength $\Delta\varepsilon$, without Drude term. $F(\omega)=1+\sum_k[a_k\cos(2\pi\tau_k\omega)+b_k\sin(2\pi\tau_k\omega)]$ accounts for the slower interference fringes that remain after this treatment, of period $1/\tau_k$; the dominant one has a period of 38--47~cm$^{-1}$, which corresponds to an optical thickness $nd=\tau/2\simeq0.11$--0.13~mm, i.e. a thickness $d\simeq40$--70~$\mu$m for refractive indices of PEPI between $n=\sqrt{\varepsilon_\infty}\simeq1.9$ and $\sqrt{\varepsilon_\mathrm{st}}\simeq2.7$~\cite{Motti2023}, comparable to that of the pressure chamber. These fringes thus most likely arise from multiple reflections in the sample. Since Eq.~(\ref{eq:ir_model}) does not treat the sample--diamond interfaces explicitly, we use $F(\omega)$ as a purely phenomenological correction. $B(\omega)$ is a Gaussian centered at the low-frequency edge of the range (35--50~cm$^{-1}$) that accounts phenomenologically for the upturn of the measured reflectivity below $\sim$60~cm$^{-1}$, where $I_0$ collapses; describing this upturn with a Drude term instead gave unstable, unphysical parameters. Each spectrum was fitted starting from the parameters obtained at the previous pressure, the first one from a multi-start search. Because the absolute reflectivity level depends on the normalization and on the sample--diamond interface, which Eq.~(\ref{eq:ir_model}) does not treat explicitly, we regard $\varepsilon_\infty$ and $\Delta\varepsilon$ as effective parameters and discuss only their relative pressure evolution, whereas $\omega_0$ is fixed by the line shape and is robust. We assessed the dependence of the parameters on the fitting choices by varying the lower (45--55~cm$^{-1}$) and upper (300--400~cm$^{-1}$) bounds of the fitted range and the number of fringe terms (1--3); the resulting spread, much larger than the statistical errors, is quoted as the uncertainty.

\section{Results}

\subsection{Structural evolution under pressure}

\begin{figure}[t]
\centering
\includegraphics[width=\columnwidth]{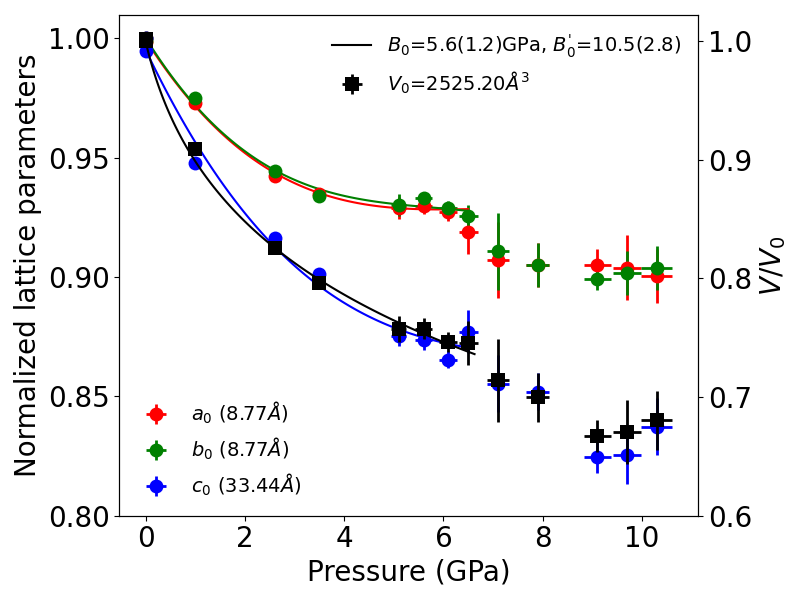}
\caption{Pressure evolution at 300~K of the PEPI lattice parameters $a/a_0$ (red circles), $b/b_0$ (green circles), $c/c_0$ (blue circles) and unit-cell volume $V/V_0$ (black squares), normalized to their ambient-pressure values. Colored lines are guides to the eye for the lattice parameters; the black line is a third-order Birch-Murnaghan fit to $V(P)$. Above 6.1~GPa, $c$ (and hence $V$) is obtained from the position of the maximum of the strongly broadened reflections along $c^*$; the error bars give the uncertainty on this position, while the broadening itself reflects the loss of stacking order (see text). The legend gives the ambient-pressure values $a_0$, $b_0$, $c_0$ and $V_0$ used for the normalization, and the parameters of the Birch-Murnaghan fit.}
\label{fig:xrd}
\end{figure}

Figure~\ref{fig:xrd} shows the pressure evolution at 300~K of the normalized lattice parameters $a/a_0$, $b/b_0$, $c/c_0$ (circles, red/green/blue respectively, with lines as guides to the eye) and of the normalized unit-cell volume $V/V_0$ (black squares), together with a third-order Birch-Murnaghan (BM3) fit to $V(P)$ (black line),
%\begin{equation}
%P(V) = \frac{3B_0}{2}\left[\left(\frac{V_0}{V}\right)^{7/3}-\left(\frac{V_0}{V}\right)^{5/3}\right]\left\{1+\frac{3}{4}(B_0'-4)\left[\left(\frac{V_0}{V}\right)^{2/3}-1\right]\right\},
%\end{equation}
yielding, from a free fit, $B_0=5.6\pm1.2$~GPa and $B_0'=10.5\pm2.8$; fixing $B_0'=4$, as done by Liu \textit{et al.}~\cite{Liu2019}, gives $B_0=10.8\pm2.5$~GPa. Even under this common constraint, our single-crystal bulk modulus remains roughly 2.5 times smaller than the $B_0=26.8$~GPa reported by Liu \textit{et al.} from a whole-pattern refinement of their synchrotron data. We return to this discrepancy, and to a possible origin for it, in Sec.~IV.

The compression is markedly anisotropic: at 6~GPa, $a$ and $b$ have contracted by $\sim$7\% from their ambient-pressure values, while $c$ (at 6.1~GPa) has contracted by $\sim$13\%, i.e. very nearly twice as much. This anisotropy is qualitatively consistent with, but quantitatively larger than, the anisotropic compression reported by Liu \textit{et al.} at a comparable pressure (6.0\% for $c$ versus 4.4--5.3\% for $a,b$ at 6.2~GPa, i.e. a ratio of order 1.2, against $\sim$1.9 here); whether this reflects a genuinely different compression curve or larger uncertainties in our manually-indexed high-pressure images remains to be understood. Between 6 and 7~GPa, as seen in Fig.~\ref{fig:xrd}, $a$ and $b$ undergo an additional, more abrupt contraction before stabilizing above 7~GPa. $c$ also decreases across this window and keeps decreasing up to $\sim$9~GPa, but its scatter between 6.1 and 6.5~GPa does not allow us to tell whether it undergoes a jump comparable to that of $a$ and $b$. The main change along the stacking direction in this pressure range is the broadening of the reflections along $c^*$, i.e. the loss of long-range stacking order, rather than a change of the average interlayer distance.

\subsection{Photoluminescence under pressure}

\begin{figure}[t]
\centering
\includegraphics[width=\columnwidth]{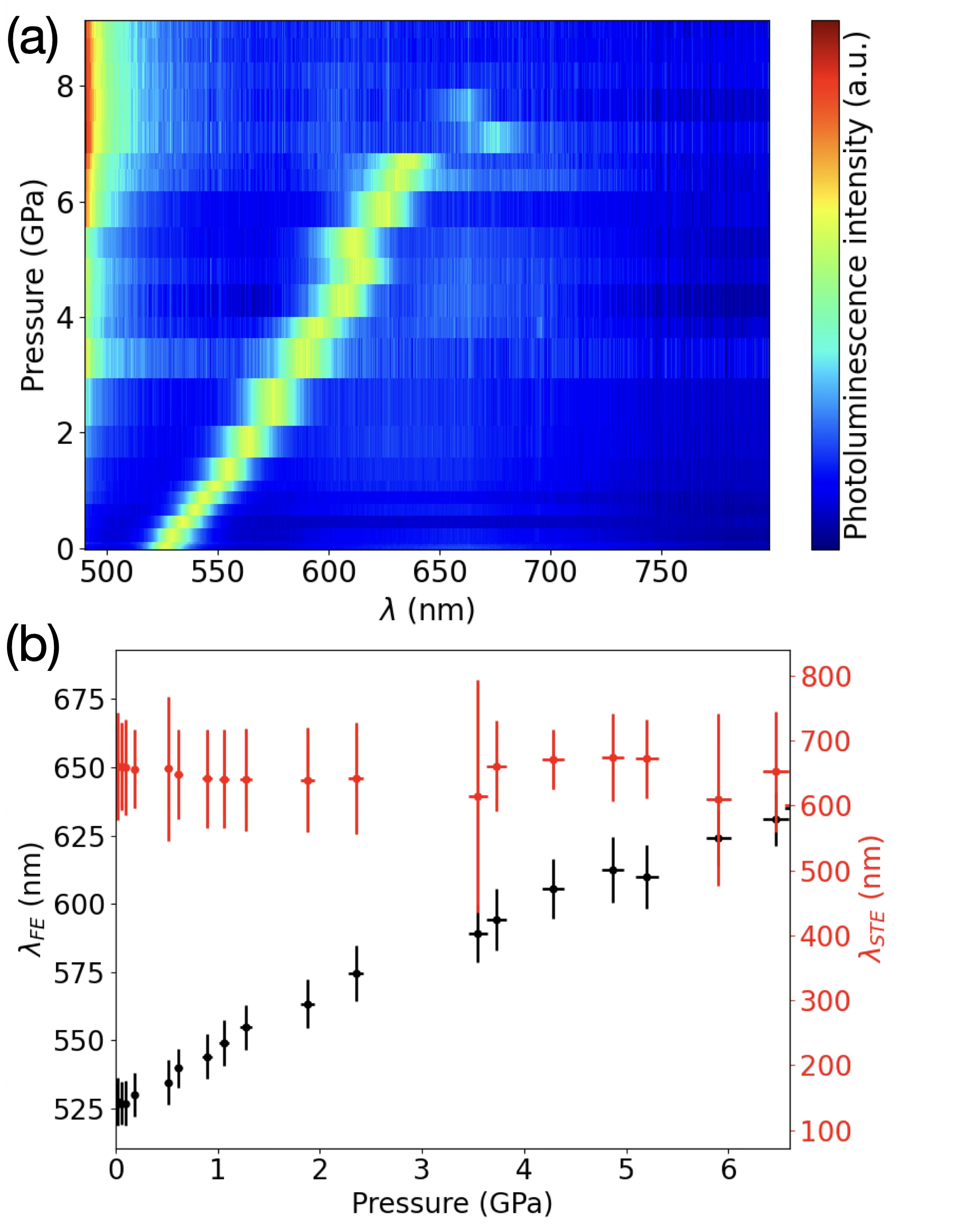}
\caption{(a) Color map of the PL intensity of PEPI as a function of wavelength and pressure at 300~K. The signal at the short-wavelength edge is the tail of the unfiltered 472~nm excitation. (b) Pressure dependence of the free-exciton (FE) and self-trapped-exciton (STE) peak positions extracted from two-Gaussian fits to the spectra in (a).}
\label{fig:pl}
\end{figure}

\begin{figure}[t]
\centering
\includegraphics[width=\columnwidth]{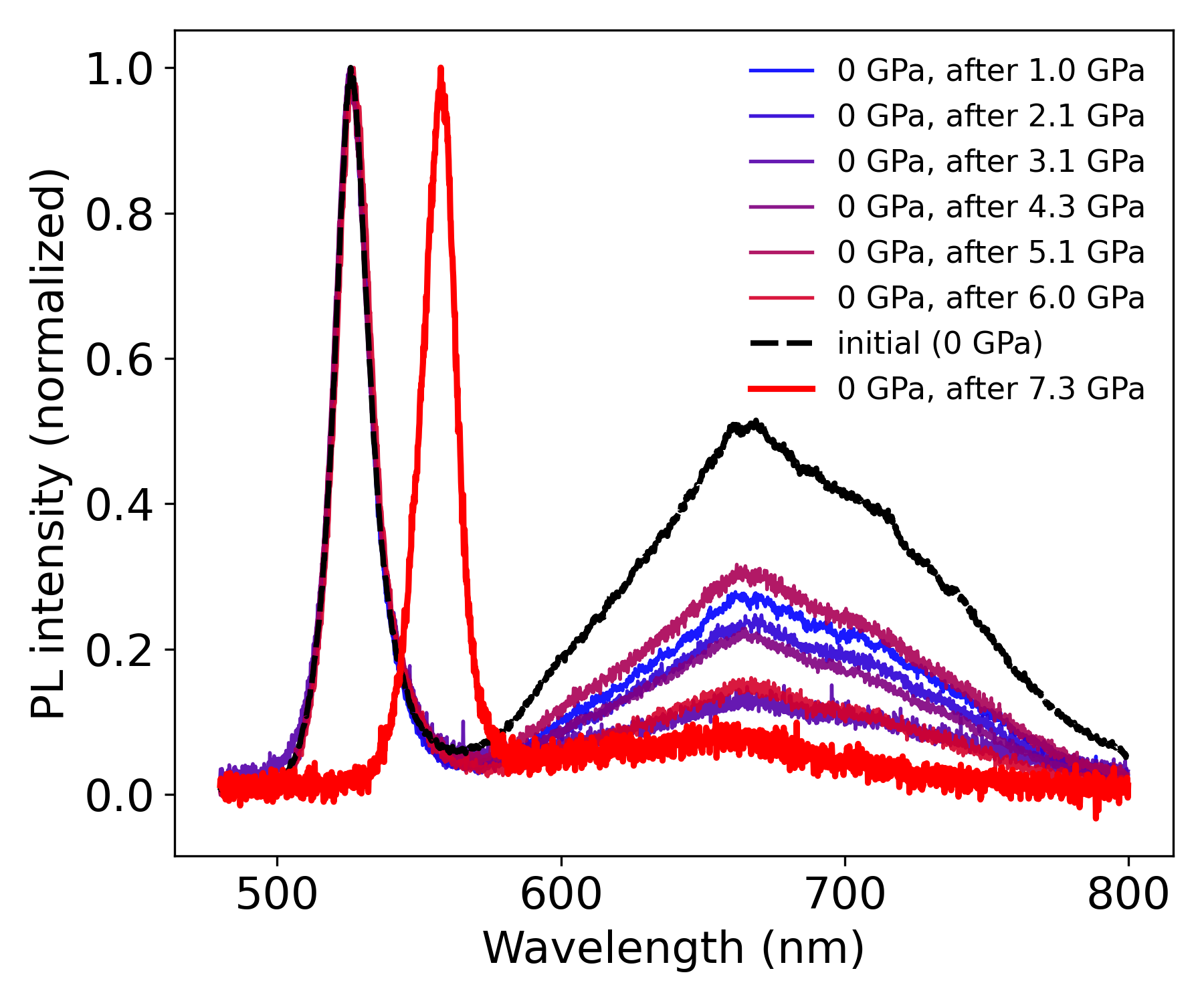}
\caption{Reversibility of the PEPI photoluminescence spectrum at ambient pressure; all spectra are normalized to the free-exciton peak. Traces from blue to crimson: spectra recorded at 0~GPa after successive compression/decompression cycles to maximum pressures of 1.0, 2.1, 3.1, 4.3, 5.1, and 6.0~GPa. Their free-exciton peak is superimposed on that of the pristine crystal (black dashed line, hidden by the colored traces at the free-exciton peak and uppermost in the self-trapped-exciton band), whereas the relative intensity of the self-trapped-exciton band varies between cycles. Red trace: spectrum recorded after releasing the membrane pressure after a cycle to 7.3~GPa, showing a strongly suppressed self-trapped-exciton band and a free-exciton peak shifted from, and not returning to, its initial position -- the onset of irreversibility.}
\label{fig:pl_reversibility}
\end{figure}

Figure~\ref{fig:pl}(a) shows a color map of the PL intensity as a function of emission wavelength (horizontal axis) and pressure (vertical axis). At low pressure, two features are visible: a narrow, intense peak near 2.4~eV assigned to the free exciton, and a broader, weaker peak near 1.9~eV assigned to the self-trapped exciton. This band is barely visible on the color scale of Fig.~\ref{fig:pl}(a) but is clear in the individual spectra (Fig.~\ref{fig:pl_reversibility}). The intense signal at the short-wavelength edge of the map, below $\sim$500~nm, which grows relative to the PL as the latter weakens under pressure, is not emitted by the sample: it is the tail of the 472~nm excitation, which is not filtered in this setup (Sec.~II). Figure~\ref{fig:pl}(b) shows the peak positions extracted from the two-Gaussian fits described above.

The FE energy decreases linearly with pressure at a rate of $-63$~meV/GPa, for a total red-shift of order 0.5~eV, over the whole pressure range. At 3.5~GPa the shift amounts to $\simeq0.22$~eV, about 1.5 times smaller than the 320~meV reported at that pressure by Liu \textit{et al.}~\cite{Liu2019}, which corresponds to an average rate of 91~meV/GPa. The STE energy, in contrast, is essentially pressure-independent within the (large) width of that band.

Between approximately 6 and 8~GPa the FE and STE peaks strongly overlap and their assignment becomes ambiguous; extrapolating the linear FE trend suggests the two peaks cross in this interval, although we cannot exclude that the ``crossing'' is an artifact of two broadened, overlapping peaks rather than a genuine level crossing. The total PL intensity decreases continuously with pressure -- we did not attempt to place this decrease on an absolute quantitative scale, given the sample-to-sample and alignment-dependent collection efficiency inherent to the manual repositioning protocol described above -- and above $\sim$8~GPa the two peaks are no longer distinguishable from the noise level; we do not observe an abrupt discontinuity in the intensity itself at the point where the peaks disappear.

Reversibility was tested by returning to low pressure after loadings to increasing maximum pressures $n=1$--7~GPa. Up to a maximum pressure of 6~GPa, the low-pressure spectrum recovers its initial peak energies and widths after full decompression, within experimental scatter (Fig.~\ref{fig:pl_reversibility}), although the intensity of the STE band relative to the FE peak varies from one cycle to the next. After a loading to 7.3~GPa -- at which the PL intensity at maximum pressure is very low and the two peaks are barely resolved -- the spectrum recovered at low pressure (residual pressure $\sim$1~GPa even after fully releasing the membrane pressure) shows a strongly suppressed STE peak and an FE peak that is shifted and does not return to its initial position, without a resolvable change in width. The onset of irreversibility is therefore bracketed between 6 and 7.3~GPa in our data, higher than the 3.5~GPa limit reported by Liu \textit{et al.}; we note, however, that their reversibility criterion was based on the FE emission alone, whereas in our data it is primarily the STE channel that fails to recover, so the two thresholds are not necessarily measuring the same underlying process.

\subsection{\texorpdfstring{Far-infrared reflectivity under pressure}{Far-infrared reflectivity under pressure}}
\label{sec:ir}

\begin{figure*}[t]
\centering
\includegraphics[width=\textwidth]{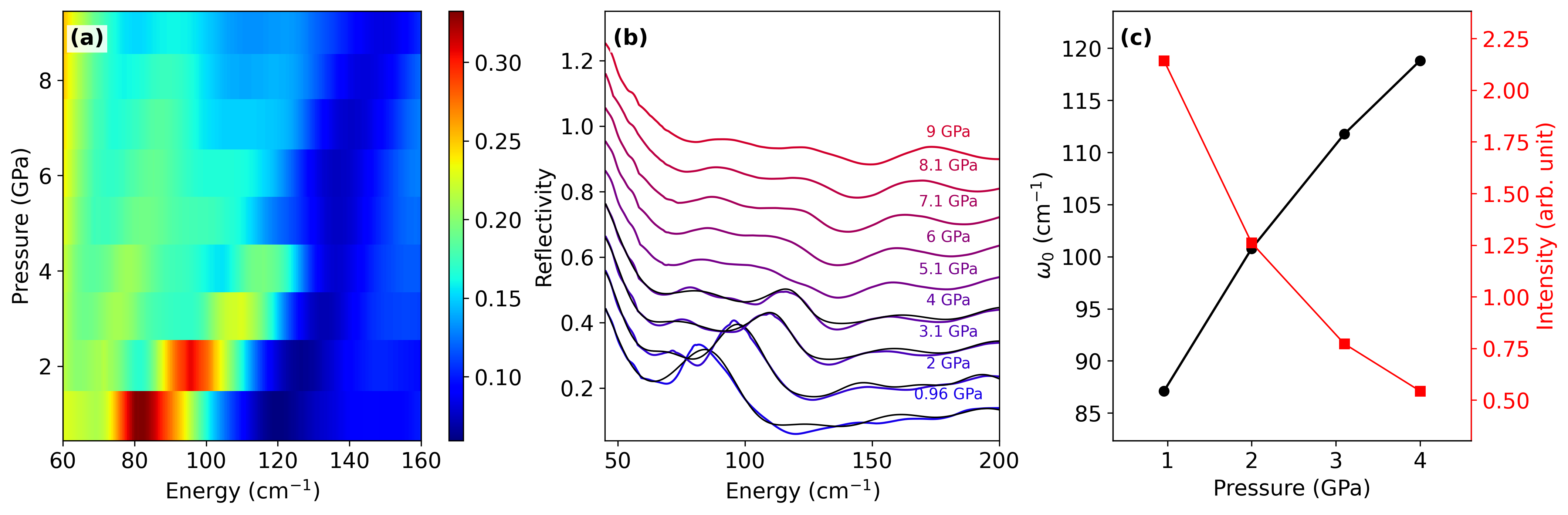}
\caption{Far-infrared reflectivity of PEPI under pressure at 300~K, with the electric field in the $ab$ plane. (a) Color map of the reflectivity as a function of energy and pressure. (b) Reflectivity spectra after removal of the fast interference fringes (colored lines, offset by 0.1 for clarity, pressure indicated on each curve) and fits with Eqs.~(\ref{eq:ir_model}) and (\ref{eq:lorentz}) (black lines), shown up to 4.0~GPa only, above which the phonon can no longer be followed reliably. The upturn below $\sim$60~cm$^{-1}$ is an artifact due to the collapse of the source intensity at the low-frequency end of the spectral range (see Sec.~II). (c) Frequency $\omega_0$ (black circles, left axis) and intensity, i.e. oscillator strength $\Delta\varepsilon$ (red squares, right axis), of the phonon as a function of pressure. The uncertainty due to the fitting choices is $\pm3$~cm$^{-1}$ on $\omega_0$ at 1~GPa and $\pm1.5$~cm$^{-1}$ at 4~GPa, and about $\pm15\%$ on $\Delta\varepsilon$.}
\label{fig:ir}
\end{figure*}

Figure~\ref{fig:ir} summarizes the FIR reflectivity of PEPI between 0.96 and 9.0~GPa. At the lowest pressure the spectrum shows a reststrahlen-like band between $\sim$75 and 100~cm$^{-1}$, which we describe with a single polar mode at $\omega_0=87\pm3$~cm$^{-1}$, on top of a featureless background, $R\simeq0.11$--0.14 between 150 and 600~cm$^{-1}$. This frequency, which extrapolates to $\simeq75$--78~cm$^{-1}$ at ambient pressure, is close to that of the 78~cm$^{-1}$ Raman mode assigned to Pb--I stretching combined with octahedral rotation in PEPI~\cite{Dragomir2018}, and falls in the range of the Pb--I stretching modes of three-dimensional lead-iodide perovskites (transverse optical mode at 63~cm$^{-1}$ in MAPbI$_3$~\cite{Sendner2016}). Since the structure is centrosymmetric, infrared- and Raman-active modes are distinct, and we only tentatively assign the infrared mode to an in-plane polar vibration of the PbI$_6$ framework; a definitive assignment requires a lattice-dynamics calculation.

Upon compression the mode hardens strongly [Fig.~\ref{fig:ir}(c)], from $87\pm3$~cm$^{-1}$ at 0.96~GPa to $119\pm1.5$~cm$^{-1}$ at 4.0~GPa, i.e. by $d\omega_0/dP\simeq10.6$~cm$^{-1}$/GPa on average (9.6--12.3~cm$^{-1}$/GPa depending on the fitting choices), or $\simeq12\%$/GPa at 1~GPa, with a slight sublinear curvature. With either of the equations of state of Sec.~III.A, this corresponds to a mode Gr\"uneisen parameter $\gamma_i=-\partial\ln\omega_0/\partial\ln V\simeq2$--2.5, i.e. the frequency increases by 2--2.5\% for each 1\% of volume reduction. At the same time its oscillator strength drops by a factor of $\simeq4$, from $\Delta\varepsilon\simeq2.2$ to $\simeq0.55$, and its spectral weight $\Delta\varepsilon\,\omega_0^2$ by a factor of $\simeq2$, from $\simeq1.6\times10^4$ to $\simeq0.8\times10^4$~cm$^{-2}$. These relative changes are robust against the fitting choices, whereas the damping, $\gamma\simeq20$--30~cm$^{-1}$, shows no significant trend. Above 4.5~GPa the mode does not disappear: a broad step followed by a reflectivity minimum remains visible in the spectra [Fig.~\ref{fig:ir}(b)], and this minimum keeps moving up, from $\simeq$135~cm$^{-1}$ at 5.1~GPa to $\simeq$145--150~cm$^{-1}$ at 9.0~GPa. The feature has however become broad and weak enough for the fit to be no longer robust against the fitting choices -- the fitted $\omega_0$ scatters between 107 and 115~cm$^{-1}$ and $\gamma$ between 25 and 50~cm$^{-1}$ -- so that we do not quote parameters above 4.5~GPa. The polar mode of the inorganic framework thus persists across the 6--7~GPa window, as expected in the absence of free carriers able to screen it.

The spectra show no sign of a free-carrier response at any pressure. Above $\sim$60~cm$^{-1}$, the reflectivity never increases with pressure: averaged over 150--300~cm$^{-1}$, it stays at $R=0.128$--0.130 from 0.96 to 6.0~GPa and then decreases to 0.124, 0.122, and 0.118 at 7.1, 8.1, and 9.0~GPa, with a similar, slightly larger, decrease (13--14\%) between 300 and 600~cm$^{-1}$, beyond the range displayed in Fig.~\ref{fig:ir}. This broadband decrease, whose onset lies between 6.0 and 7.1~GPa, is the only change of the FIR response in the pressure window where the XRD and PL anomalies occur. The upturn of the measured reflectivity below $\sim$60~cm$^{-1}$, $R(45$--$55~\mathrm{cm}^{-1})\simeq0.35$--0.38, is present at all pressures with an almost unchanged amplitude; it coincides with the collapse of $I_0$, and we attribute it to the normalization rather than to the sample (Sec.~II).

\section{Discussion}

The linear red-shift of the free-exciton emission is interpreted, following Liu \textit{et al.}~\cite{Liu2019}, as resulting from the reduction of quantum confinement~\cite{Tanaka2002} in the inorganic layer as the interlayer (organic) spacing is compressed: the organic bilayer acts as a soft spring that absorbs most of the strain at low pressure, progressively lowering the confining barrier seen by carriers in the PbI$_6$ slab.

The bulk modulus found here ($B_0=10.8\pm2.5$~GPa at fixed $B_0'=4$) is about 2.5 times smaller than the $B_0=26.8$~GPa reported by Liu \textit{et al.}~\cite{Liu2019}. Both studies used silicone oil as pressure-transmitting medium, so that the pressure environment is an unlikely origin of the discrepancy. A genuinely softer lattice is not supported by the PL either: at 3.5~GPa the red-shift of the free exciton is about 1.5 times smaller here than in Ref.~\cite{Liu2019} (0.22 vs 0.32~eV, Sec.~III.B), whereas a softer lattice would be expected to give a larger red-shift at a given pressure. The larger contractions of $a$, $b$ and $c$ found here (7\% and 13\% at 6~GPa, against 4.4--5.3\% and 6.0\% in Ref.~\cite{Liu2019}) are not an independent observation, but another expression of the same difference in compressibility. The crystals were also grown by different methods -- slow cooling of an aqueous hydroiodic acid solution here, inverse-temperature crystallization in $\gamma$-butyrolactone in Ref.~\cite{Liu2019} -- so that a different density of defects or stacking faults cannot be excluded. However, the main difference lies in the diffraction measurement itself: ours was performed on a single crystal, whereas Liu \textit{et al.} refined whole powder patterns. Microstrain or texture in a powder of such a soft, layered compound could stiffen its apparent response, but the present data do not allow us to establish this.

The markedly weaker pressure dependence of the STE emission suggests that the self-trapped state is comparatively decoupled from the average lattice parameters. A plausible origin is that the STE forms at pre-existing structural defects rather than through a delocalized exciton-lattice interaction sensitive to the global unit cell~\cite{Kahmann2020,Kahmann2022} (see also Ref.~\cite{Yu2026} for a recent perspective on this debate); if so, its energy would be governed by local, defect-specific relaxation rather than by $a$, $b$, or $c$ directly. This hypothesis could be tested by deliberately introducing defects (e.g., by ion irradiation)~\cite{Plantevin2019} and monitoring whether the STE peak is enhanced without a corresponding change in its pressure dependence.

The infrared data also bear on the low-pressure regime. The in-plane polar mode near 87~cm$^{-1}$ hardens much faster than the lattice compresses ($\gamma_i\simeq2$--2.5): although the organic spacer absorbs most of the strain, the in-plane Pb--I bonding is itself strongly affected below 4~GPa, in line with the $\simeq4\%$ contraction of $a$ and $b$ between 1 and 3.5~GPa (Fig.~\ref{fig:xrd}). The halving of its spectral weight is more surprising. For an isolated polar mode, $\Delta\varepsilon\,\omega_0^2\propto Z^{*2}/(\mu V)$, where $Z^*$ is the mode effective charge, $\mu$ the reduced mass of the ions involved in the vibration, which does not depend on pressure, and $V$ the cell volume, so that the $\simeq13$--15\% volume reduction between 1 and 4~GPa alone would increase it. The data therefore imply either a decrease of $Z^*$ by a factor of $\simeq1.5$ or a transfer of spectral weight to other infrared-active modes. In a centrosymmetric structure the mode can mix only with odd-parity modes, not with the Raman-active ones; natural candidates are the low-frequency modes of the organic cation, such as the odd-parity counterparts expected for the phenyl-ring modes found near 106~cm$^{-1}$ in Raman spectra~\cite{Dragomir2018}, a range that the mode crosses as it hardens. A decrease of $Z^*$ could in turn result from a change of the octahedral tilts and of the polarity of the Pb--I bonds if the N--H$\cdots$I hydrogen bonds between the ammonium group and the inorganic layer strengthen under compression, which mid-infrared measurements of the N--H modes could test. A lattice-dynamics calculation under pressure would distinguish these possibilities. In either case, the contribution of this mode to the static dielectric screening, $\Delta\varepsilon$, and hence its polar (Fr\"ohlich-type) coupling to carriers and excitons, is strongly reduced under pressure. Since excitons in PEPI couple strongly to low-frequency optical phonons of the Pb--I layers, which gives them a polaronic character~\cite{Thouin2019}, this reduction should be taken into account in any model of the pressure dependence of the FE and STE emissions; the lowest-frequency Pb--I modes ($\lesssim50$~cm$^{-1}$), which dominate this coupling according to Ref.~\cite{Thouin2019}, lie however below our spectral window.

The central result of this work is the near-coincidence, between 6 and 7~GPa, of (i) an abrupt additional contraction of $a$ and $b$, (ii) a pronounced broadening of the reflections along $c^*$ and the correspondingly short correlation length along the stacking direction, (iii) an apparent convergence of the FE and STE emission energies accompanied by a strong PL quenching, and (iv) the onset of irreversibility upon decompression. Such a coincidence of anomalies -- a lattice collapse together with the loss of the emission -- could a priori signal either an electronic instability -- for instance a precursor to a semiconductor-to-metal transition, in loose analogy with the pressure-induced volume collapse of SmS~\cite{Jayaraman1970} -- or a structural transformation of the stacking. The fact that the FE emission is still detected near 2.0~eV at 6--7~GPa already argues against a closing of the gap, but the PL quenching alone cannot discriminate between the two scenarios, since non-radiative recombination via disorder-induced localized states would produce an outwardly similar quenching without requiring the gap to close; the far-infrared data of Sec.~\ref{sec:ir}, by contrast, test the electronic scenario directly. This lattice behavior differs from that reported by Liu \textit{et al.}~\cite{Liu2019} in the same pressure range: their compression saturates into a plateau between 6.2 and 10.2~GPa, whereas we observe an additional contraction of $a$ and $b$.

The far-infrared reflectivity rules out the metallization scenario. With the electric field in the $ab$ plane, the measurement probes the PbI$_4$ layers, in which metallic conduction would develop first. A metallic, or even a heavily doped, state would raise the reflectivity in the 60--300~cm$^{-1}$ range, whereas we observe a slight decrease. Adding to Eq.~(\ref{eq:lorentz}) a conductivity $\sigma_1$ that is frequency-independent in this range, as expected for incoherent transport, we find that $\sigma_1\gtrsim3~\Omega^{-1}$cm$^{-1}$ (5--10~$\Omega^{-1}$cm$^{-1}$ if the sample--diamond interface is taken into account) would increase $R$ near 70--100~cm$^{-1}$ by more than our sensitivity of $\simeq0.02$, set by the interference fringes. We therefore conclude that $\sigma_1\lesssim10~\Omega^{-1}$cm$^{-1}$ up to 9~GPa. This is more than an order of magnitude below the conductivity of even the most incoherent metal, for which the mean free path reaches the interatomic distance~\cite{Gunnarsson2003}: for a layered conductor, this Ioffe-Regel limit corresponds to a sheet conductance of order $e^2/h$ per layer, i.e. $\sigma\sim(e^2/h)/(c/2)\approx2\times10^2~\Omega^{-1}$cm$^{-1}$ for PEPI. For coherent carriers, a screened plasma edge above 60~cm$^{-1}$ would be readily visible, which bounds the plasma frequency to $\omega_p\lesssim300$~cm$^{-1}$ and the carrier density to $n\lesssim10^{18}\,(m^*/m_e)$~cm$^{-3}$. This conclusion is consistent with our PL data: at 6--7~GPa the free-exciton emission still lies near 2.0~eV, and a linear extrapolation of its $-63$~meV/GPa red-shift would close the optical gap only around 35--40~GPa. Three loopholes remain: a metallic phase occupying a small, non-percolating volume fraction; an out-of-plane response, which our geometry does not probe; and an electronic change that does not create free carriers, such as a modification of the band edges or of the exciton, to which the FIR response is blind.

The only FIR signature of the 6--7~GPa window is the broadband decrease of $R$ by $\simeq10\%$ between 6.0 and 7.1~GPa. Within Eq.~(\ref{eq:lorentz}), it would correspond to a decrease of $\varepsilon_\infty$, i.e. of the electronic polarizability, which is the opposite of what is expected when the gap shrinks, since $\varepsilon_\infty-1$ scales as the inverse square of the average (Penn) gap~\cite{Penn1962}. A more mundane, and in our view more likely, origin is an increase of diffuse scattering by a sample that becomes rougher or fragmented, which reduces the specularly reflected intensity at all frequencies. Consistently, the relative decrease is slightly larger at high frequency ($\simeq9\%$ at 150--300~cm$^{-1}$ and 13--14\% at 300--600~cm$^{-1}$), as expected for scattering by surface roughness, although a change in the optical alignment of the cell cannot be excluded. In either reading, the infrared response shows no electronic softening in this window, and the coincidence of the onset of this decrease with the XRD and PL anomalies, in a separate loading with a different pressure medium, indicates that the 6--7~GPa window is a property of the sample rather than of a given loading.

The anomalies near 6--7~GPa are therefore structural in origin, and we attribute them to a pressure-induced order-disorder transition of the organic-spacer stacking along $c$. The pronounced broadening of the reflections along $c^*$ above 6.1~GPa, corresponding to a strongly reduced correlation length along the stacking direction, is direct structural evidence for increasing stacking disorder; such disorder could plausibly drive both the strong, non-radiative PL quenching (via defect/localization channels) and the loss of reversibility (if the disordered stacking does not fully re-order upon decompression on experimental timescales), without any closing of the electronic gap. Microscopically, the loss of registry between successive layers, possibly accompanied by local distortions of the PbI$_4$ sheets at stacking faults, may create localized states that act as non-radiative recombination centers for both free and self-trapped excitons; if the stacking does not re-order upon decompression, these centers persist, which would explain why the emission spectrum recovered after a cycle to 7.3~GPa remains modified, the STE channel in particular. Two caveats apply. First, the PL intensity already decreases continuously below 6~GPa, without a resolvable discontinuity (Sec.~III.B), so that stacking disorder can account at most for the last stage of the quenching, above 6~GPa, and for its irreversibility, not for the whole decrease. Second, the link rests on a coincidence in pressure between independent measurements, performed on different loadings, rather than on a demonstrated causal relation.

Several measurements would test this picture directly. First, diffuse x-ray scattering along $c^*$ under pressure, ideally on the same loading as the PL, would characterize the nature of the stacking disorder (stacking faults or loss of long-range order) and its reversibility. Second, time-resolved PL under pressure would test whether the quenching above 6~GPa results from an increase of the non-radiative recombination rate, as expected if disorder-induced defects are responsible. Third, extending the infrared measurements below 45~cm$^{-1}$, where the lowest Pb--I modes lie, and to the out-of-plane polarization, or measuring the resistivity under pressure, would close the remaining loopholes of the metallization test. Complementary variable-temperature, high-pressure PL and XRD (not attempted in the present study, which was performed at 300~K only) would help separate the thermal and pressure contributions to the lattice and electronic response, and directly test whether the 6--7~GPa anomalies and their irreversibility depend on temperature, as expected if the disordering of the stacking is kinetically controlled rather than an equilibrium phase transition.

\section{Conclusion}

We have studied PEPI under hydrostatic pressure up to 10~GPa by x-ray diffraction, photoluminescence and far-infrared spectroscopy, following for the first time the self-trapped exciton together with the free exciton. The free exciton red-shifts linearly with pressure, consistent with a reduction of interlayer confinement, while the self-trapped exciton is comparatively pressure-independent, pointing to a more local, likely defect-related origin. Between 6 and 7~GPa, we observe a convergence of structural (anisotropic lattice collapse, loss of $c$-axis order), optical (PL quenching, apparent FE-STE convergence), and reversibility anomalies. Far-infrared reflectivity, which probes the in-plane low-energy electrodynamics, shows no free-carrier response up to 9~GPa ($\sigma_1\lesssim10~\Omega^{-1}$cm$^{-1}$) and only a modest broadband decrease of the reflectivity in this window, which excludes a bulk semiconductor-to-metal transition at room temperature. These anomalies are therefore structural: we propose that the pressure-induced disordering of the organic-layer stacking along $c$ is the main cause of the quenching of the PL above 6~GPa and of its irreversibility, a hypothesis that diffuse x-ray scattering and time-resolved PL under pressure can test directly. Below 4.5~GPa, the infrared data further reveal a strong hardening ($\gamma_i\simeq2$--2.5) and a halving of the spectral weight of an in-plane polar mode of the inorganic framework, i.e. a pressure-weakened polar lattice response. Both the link between stacking disorder and PL quenching and the microscopic origin of the self-trapped exciton identified here motivate further experiments combining high pressure, variable temperature, and controlled defect densities in this and related 2D perovskites.

\section*{Acknowledgments}
The Institute for Sustainable Energy of the University Paris-Saclay and Paris Ile-de-France Region in the framework of DIM MaTerRE (project DAC-VX) are acknowledged for the funding of this project. We acknowledge SOLEIL for provision of synchrotron radiation facilities on the AILES beamline (proposal 99260237). A.C. acknowledges funding from the European Union's Horizon Europe programme under the Marie Sk\l{}odowska-Curie COFUND grant agreement No.~101216532 (UPSaclay-STAR$\phi$).

\bibliographystyle{apsrev}
\bibliography{biblio_v7}

\end{document}